\documentclass[preprint,12pt]{elsarticle}

\usepackage{amsmath}
\usepackage{amssymb}
\usepackage{graphicx}
\usepackage{caption}
\usepackage{array}
\usepackage{epstopdf}
\usepackage{hyperref}
\usepackage{booktabs}
\usepackage{geometry}
\usepackage{subcaption}
\usepackage{threeparttable}
\usepackage{tabularx}
\usepackage{placeins}

\begin{document}

\begin{frontmatter}

\title{Market-Merit-Preserving Control Selection for AC Optimal Power Flow Using Explainable and Physics-Informed Graph Neural Networks}

\author{Mohamed Abuella\corref{cor1}}
\ead{mhdabuella@gmail.com}
\cortext[cor1]{Any feedback is welcome via email.}

\affiliation{organization={Independent Researcher},
             city={Newcastle upon Tyne},
             country={United Kingdom}}

\begin{abstract}
Solving the AC Optimal Power Flow (AC-OPF) problem in large transmission grids is demanding because of high control dimensionality, and unrestricted redispatch can depart from the wholesale market schedule. This paper presents a two-stage, market-merit-preserving control-selection framework on the rated IEEE 300-bus benchmark (294 controls) under three load levels: 1.0$\times$, 1.1$\times$, and 1.2$\times$. Starting from a merit-order DC-OPF schedule, Stage~1 activates only voltage and reactive controls; Stage~2 unlocks top-ranked generator active powers ($P_g$) only if violations remain. AC Sensitivity is compared with three explainable methods, GNN-Grad, GNN-SHAP, and Global GNN-SHAP, built on a load-aware physics-informed graph neural network (GNN), under identical round budgets and against a full-space benchmark. At nominal load, all four methods removed every violation without redispatching non-slack generators, whereas full-space optimization shifted $P_g$ by 1,602~MW for a 0.5\% lower cost. At 1.1$\times$, with up to 30 generators redispatched, AC Sensitivity, GNN-Grad, and Global GNN-SHAP restored feasibility (GNN-SHAP left two violations); Global GNN-SHAP had the lowest cost and a 943~MW shift, against 1,542~MW for full space. At 1.2$\times$, no selective method reached feasibility; Global GNN-SHAP left the fewest violations (58, against 74--127; 43 for full space) with about half the full-space redispatch. Results are from single, iteration-capped runs and do not establish general superiority.
\end{abstract}


\end{frontmatter}


\section{Introduction}
\label{sec:introduction}
The AC-OPF minimizes generation cost subject to nonlinear AC power-flow equations, bus voltage limits, branch thermal ratings, and generator capability bounds. In the IEEE 300-bus system, with 300 buses, 283 lines, 128 transformers, and 69 generating units, optimizing all 294 controls simultaneously increases solver dimensionality and operational complexity.

In wholesale markets, generator active powers are cleared in merit order before network security remediation. Operators therefore benefit from relieving violations first with voltage setpoints, transformer taps, and shunt compensators, and from redispatching only the most effective generators when those measures are insufficient. This raises two questions: which controls to activate, and how to rank them reliably as the grid becomes more stressed.

This paper pairs a load-aware physics-informed GNN surrogate with a two-stage hierarchy and a common round structure, so that finite-difference AC Sensitivity and three explainable surrogate-based methods (GNN-Grad, GNN-SHAP, and Global GNN-SHAP) can be compared on equal control budgets. The main contributions are:
\begin{itemize}
    \item A two-stage, market-merit-preserving protocol that unlocks voltage and reactive controls first and generator active powers only if violations remain.
    \item An equal-round comparison of local and precomputed global SHAP attributions, GNN gradients, and AC sensitivities, with all power-flow evaluations counted and a full-space benchmark.
    \item Results at three load levels, including cases where selective methods are matched or beaten by full-space optimization, and a statement of the limitations.
\end{itemize}

\section{Related Work}
\label{sec:related_works}
Research on AC-OPF control selection, surrogate modeling, explainable AI (XAI), and market-preserving dispatch spans four complementary areas:

\begin{enumerate}
    \item {Sensitivity-Based Control Selection and Variable Reduction:} Classical AC-OPF frameworks utilize linearized Jacobian and Lagrangian sensitivity matrices around an operating point to rank control effectiveness \cite{dommel1968optimal}. While locally exact, calculating sensitivities via finite differences introduces prohibitive computational costs on large-scale grids. To address dimensionality bottlenecks, recent approaches leverage sensitivity matrix factorizations \cite{abuella2016selection} and hierarchical graph neural networks (GNNs) \cite{pham2025constraints} to predict congested lines and binding constraints, enabling targeted control variable reduction on open benchmarking platforms \cite{zimmerman2011matpower, thurner2018pandapower, babaeinejadsarookolaee2019power}.
    
    \item {Physics-Informed and Topology-Aware GNN Surrogates:} Message-passing GNNs natively capture physical network admittance and non-Euclidean connectivity \cite{kipf2017semi}, allowing deep learning surrogates to approximate optimal generator dispatches and power-flow solutions orders of magnitude faster than iterative solvers \cite{owerko2020optimal}. Integrating physics-informed loss priors \cite{karniadakis2021physics}, topology-aware gated recurrent architectures \cite{jadhav2026enhancing}, dynamic graph convolutions \cite{wang2026interpretable}, and hierarchical contingency decomposition \cite{wang2026hierarchical} substantially improves prediction fidelity and numerical stability under heavy loading and $N-1$ contingency regimes.
    
    \item {Shapley-Based Attribution and XAI in Power Systems:} Game-theoretic attribution techniques such as SHAP \cite{lundberg2017unified} and axiomatic Expected/Integrated Gradients \cite{sundararajan2017axiomatic, erion2021improving} systematically quantify input feature contributions to differentiable model outputs. Aggregating local Shapley explanations provides global feature importance profiles \cite{lundberg2020local}, while recent applications of SHAP to OPF surrogates demonstrate feature-level vulnerability assessment and operational sensitivity analysis \cite{monzurul2026defense}.
    
    \item {Market-Preserving Dispatch and Methodological Gaps:} Wholesale electricity markets clear active generator schedules ($P_g$) according to commercial merit order prior to security remediation \cite{pambour2017saint, lohr2020optimal}. Unrestricted neural surrogates often alter active generation arbitrarily, causing financial market shifts and uncompensated uplifts. A critical gap remains across three main areas:
    \begin{itemize}
        \item {Absence of Equal-Budget Benchmarking:} Existing literature lacks systematic comparisons evaluating local attributions (GNN-Grad, local GNN-SHAP), precomputed global attributions (Global GNN-SHAP), and classical AC sensitivities under identical control variable budgets ($k$).
        \item {Neglect of Market Merit Order:} Current GNN surrogates do not restrict initial remedial actions to voltage and reactive controls ($V_g, T, Q_{\text{sh}}$) while freezing active generation ($P_g$) at economic merit order.
        \item {Verification on Large Grids:} Unified XAI-guided control selection frameworks are rarely evaluated and verified via full AC power-flow solves on heavily congested, large transmission networks with at least 300 buses.
    \end{itemize}
\end{enumerate}

\section{Methodology}
\label{sec:methodology}

\begin{figure}[htbp]
    \centering
    \includegraphics[width=\textwidth]{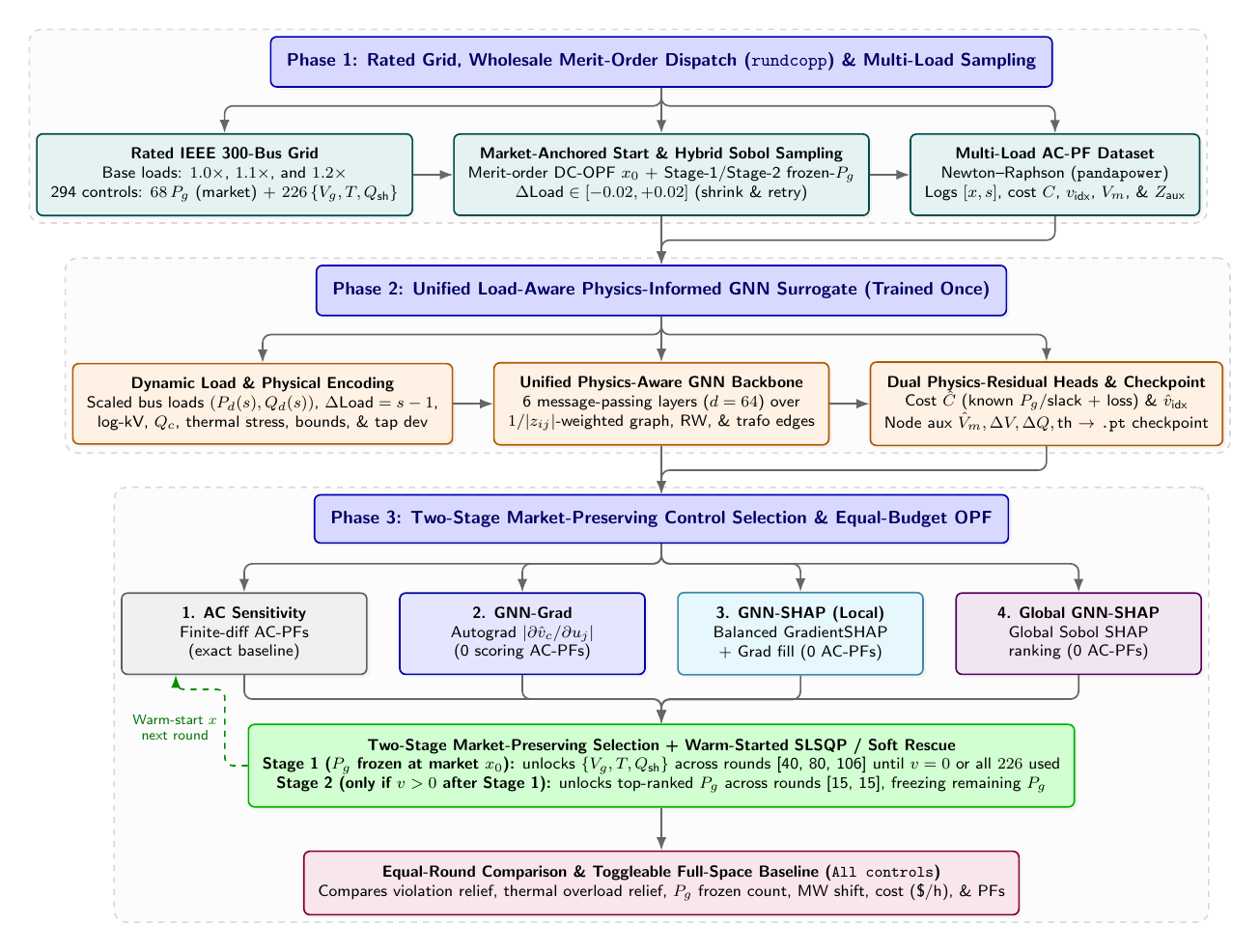}
    \caption{Overview of the three-phase market-preserving two-stage adaptive control-selection framework for the rated IEEE 300-bus system.}
    \label{fig:methodology_diagram}
\end{figure}

Figure~\ref{fig:methodology_diagram} summarizes the proposed three-phase framework, spanning market-anchored multi-load data generation (Phase~1), unified physics-informed GNN surrogate training (Phase~2), and two-stage market-preserving control selection with equal-budget AC-OPF evaluation (Phase~3).

\subsection{Rated IEEE 300-Bus System and Merit-Order Initialization}
\label{sec:sys_init}
The benchmark network is \texttt{pandapower.networks.case300()} \cite{zimmerman2011matpower,christie1993power,thurner2018pandapower}, comprising 300 buses, 283 transmission lines, 128 transformers, 69 generating units, and 29 shunt compensators. Branch thermal ratings are assigned as $1.3\times$ the $1.0\times$ base-case snapshot loading with a 50~MVA floor. The full control vector $x \in \mathbb{R}^{294}$ partitions into $68$ non-slack generator active powers $P_g$ and $226$ voltage/reactive controls $\{V_g, T, Q_{\text{sh}}\}$ (69 generator voltage setpoints $V_g$, 128 continuous transformer tap ratios $T$, and 29 shunt elements $Q_{\text{sh}}$).

Experiments are conducted at three load scaling levels $s \in \{1.0, 1.1, 1.2\}$, corresponding to total active loads of 23,847.7~MW, 26,232.4~MW, and 28,617.2~MW, respectively. At each load level, a wholesale merit-order DC-OPF (\texttt{pandapower.rundcopp}) establishes the market-anchored starting schedule $x_0$, which is subsequently evaluated with a full Newton--Raphson AC power flow (\texttt{pandapower}) to obtain the initial operating point and active constraint violations.

\subsection{Hybrid Sobol Sampling and Load-Aware Physics-Informed GNN}
\label{sec:gnn_surrogate}
To train a single surrogate across operating regimes, hybrid global and local Sobol sequences \cite{sobol1967distribution} are generated around $x_0$ using Stage-1 and Stage-2 frozen-$P_g$ perturbations within $\pm 0.15$ of each control's operating range, paired with local load perturbations $\Delta\text{Load} = s - 1 \in [-0.02, +0.02]$ (applying shrink-and-retry if power flow diverges). Evaluating these samples via AC power flow yields 4,338 converged training states across the three load levels, logging $[x, s]$, generation cost $C$, aggregate violation index $v_{\text{idx}}$, bus voltage magnitudes $V_m$, and node-level auxiliary violation vectors $Z_{\text{aux}}$ covering bus voltage deviations ($\Delta V$), generator reactive excesses ($\Delta Q$), and thermal overloads ($\text{th}$).

A unified load-aware physics-informed GNN (6 message-passing layers, hidden dimension $d = 64$) is trained once on this multi-load dataset over a $1/|z_{ij}|$-weighted grid graph augmented with random-walk (RW) and transformer edge features. Bus and branch inputs encode scaled loads $(P_d(s), Q_d(s))$, $\Delta\text{Load}$, $\log\text{-kV}$, shunt reactive capacity $Q_c$, thermal stress ratios, operating bounds, and tap deviations. Dual physics-residual heads predict total generation cost $\hat{C}$ (combining known active-power dispatch costs with learned slack/loss residuals) and aggregate violation index $\hat{v}_{\text{idx}}$, alongside dense bus-voltage predictions $\hat{V}_m$ and node-level auxiliary violation heads for $\Delta V$, $\Delta Q$, and thermal overloads. If Stage~2 is triggered during online dispatch, the surrogate checkpoint may undergo a one-time local fine-tuning step on samples collected after Stage~1; all resulting power flows are charged to that method's PF budget.

\subsection{Normalized Control Scoring and Greedy Violation Coverage}
\label{sec:control_scoring}
Let $u_j = (x_j - x_{j,\min}) / (x_{j,\max} - x_{j,\min}) \in [0, 1]$ denote the normalized control variable for candidate $j$, and let $\mathcal{C}_{\text{viol}}$ denote the active violated constraints ($\Delta V$, $\Delta Q$, and branch thermal or slack-bus overloads) with current violation magnitudes $v_c > 0$. Four scoring methods construct a normalized sensitivity matrix $A \in \mathbb{R}_{\ge 0}^{|\mathcal{C}_{\text{viol}}| \times |\mathcal{U}_{\text{cand}}|}$ (or a global importance ranking) at iterate $x$:
\begin{itemize}
    \item {AC Sensitivity (finite-difference reference baseline):} Central finite-difference AC power-flow sensitivities with step $\Delta x_j$ along coordinate $e_j$:
    \begin{equation}
        A[c, j] = \frac{\left|\operatorname{aux}_c(x + \Delta x_j e_j) - \operatorname{aux}_c(x - \Delta x_j e_j)\right|}{2|\Delta x_j| / (x_{j,\max} - x_{j,\min})},
        \label{eq:sens_exact}
    \end{equation}
    where $\operatorname{aux}_c(\cdot)$ is the AC-PF violation magnitude for constraint $c$ (switching to generation cost sensitivity once feasible).

    \item {GNN-Grad:} Surrogate autograd sensitivities averaged over $\pm 5\%$ local perturbations around $x$ at fixed load $s$ (requiring zero scoring AC-PFs):
    \begin{equation}
        A[c, j] = \mathbb{E}_{\tilde{x} \approx x}\!\left[\left|\frac{\partial \hat{v}_c(\tilde{x})}{\partial x_j}\right| (x_{j,\max} - x_{j,\min})\right],
        \label{eq:sens_grad}
    \end{equation}
    switching to $|\partial \hat{C}/\partial u_j|$ once all violations are cleared.

    \item {GNN-SHAP (Local):} Local GradientSHAP / Expected Gradients \cite{lundberg2017unified,erion2021improving} with baseline $x$ over $\pm 15\%$ local perturbations (zero scoring AC-PFs), evaluated on up to 36 violated constraints balanced across $\Delta V$, $\Delta Q$, and thermal types:
    \begin{equation}
        A[c, j] = \frac{\mathbb{E}_{\tilde{x} \approx x}\!\left[\left|\phi_{c,j}(\tilde{x})\right|\right]}{\mathbb{E}_{\tilde{x} \approx x}\!\left[|\tilde{x}_j - x_j| / (x_{j,\max} - x_{j,\min})\right]},
        \label{eq:sens_shap}
    \end{equation}
    where $\phi_{c,j}(\tilde{x})$ is the attribution of $\hat{v}_c$ to control $j$; any remaining constraints beyond the 36-constraint cap are filled via Eq.~\eqref{eq:sens_grad}.

    \item {Global GNN-SHAP:} Computes a single load-level ranking once from mean $|\mathrm{SHAP}|$ shares across Sobol probe samples (zero online scoring AC-PFs), using the violation-index share while $v_{\text{idx}} > 0$ and the generation-cost share once feasible.
\end{itemize}

While violations persist, AC Sensitivity, GNN-Grad, and GNN-SHAP select each round's batch of $m_r$ controls without replacement from the currently eligible pool $\mathcal{U}_{\text{cand}}$ via submodular greedy violation coverage:
\begin{equation}
    j^* = \arg\max_{j \in \mathcal{U}_{\text{cand}} \setminus S} \sum_{c \in \mathcal{C}_{\text{viol}}} \left[ \min\!\left(v_c,\; \operatorname{cur}_c + A[c, j]\right) - \min\!\left(v_c,\; \operatorname{cur}_c\right) \right],
    \label{eq:greedy_cover}
\end{equation}
where $S$ is the cumulative active control set and $\operatorname{cur}_c = \sum_{i \in S} A[c, i]$ tracks the cumulative first-order relief already assigned to constraint $c$. Global GNN-SHAP directly admits the top-$m_r$ unselected controls from its precomputed ranking.

\subsection{Two-Stage Market-Preserving Protocol and Equal-Budget OPF}
\label{sec:two_stage_protocol}
To preserve the merit-order market dispatch whenever network controls suffice, control unlocking follows a strict two-stage hierarchy:
\begin{enumerate}
    \item {Stage 1 ($P_g$ frozen at $x_0$):} All 68 generator active powers remain fixed at their market dispatch. Only voltage and reactive controls $\mathcal{U}_{\text{cand}}^{(1)} = \{V_g, T, Q_{\text{sh}}\}$ are unlocked across three rounds of batch sizes $[40, 80, 106]$ (cumulative active controls: $40, 120, 226$ of $226$). If feasibility ($v = 0$) is reached in Stage~1, $P_g$ is never unlocked, yielding zero market-schedule shift.
    \item {Stage 2 (selective $P_g$ redispatch):} Entered only if violations persist after all 226 voltage/reactive controls are active. Top-ranked active-power controls from $\mathcal{U}_{\text{cand}}^{(2)} = \{P_g\}$ are unlocked across two rounds of sizes $[15, 15]$ (up to 30 of 68 $P_g$), while all unselected generators remain frozen at $x_0$.
\end{enumerate}

In each round $r$, a reduced-space AC-OPF minimizes generation cost over the active subset $S_r$ using warm-started SLSQP \cite{kraft1988software} (capped at 22 iterations) initialized from the previous round's solution $x^{(r-1)}$, guarded by a thermal-aware acceptance check and a bounded soft rescue step. Methods reaching feasibility before the final round continue optimizing cost over their eligible pool up to the common round budget. All four methods are compared under identical round budgets against a full-space baseline (\texttt{All controls}, optimizing all 294 variables simultaneously) in terms of remaining total and thermal violations, frozen $P_g$ count, non-slack active-power shift ($\sum_i |P_{g,i} - P_{g,0,i}|$), generation cost (\$/h), total AC power-flow evaluations, and wall-clock runtime.

\section{Results and Discussion}
\label{sec:results}
\subsection{GNN Surrogate Fidelity and Global GNN-SHAP Control Importance}
Across the three load levels, the surrogates achieve cost $R^2$ of 0.995, 0.993, and 0.987 and violation-index $R^2$ of 0.974, 0.971, and 0.972. The node-level auxiliary heads attain $R^2$ of 0.974, 0.974, and 0.974 (voltage), 0.996, 0.996, and 0.996 (generator $Q$), and 0.97, 0.97, and 0.97 (thermal). At 1.0$\times$ load the five highest-ranked controls by combined global GNN-SHAP share are \texttt{Pg170}, \texttt{Pg98}, \texttt{Pg165}, \texttt{Pg263}, \texttt{Pg166}. The figures show the top 16 and 12 controls; all 294 are available in the HTML dashboard.

\begin{figure}[htbp]
    \centering
    \begin{subfigure}[b]{0.32\textwidth}
        \includegraphics[width=\textwidth]{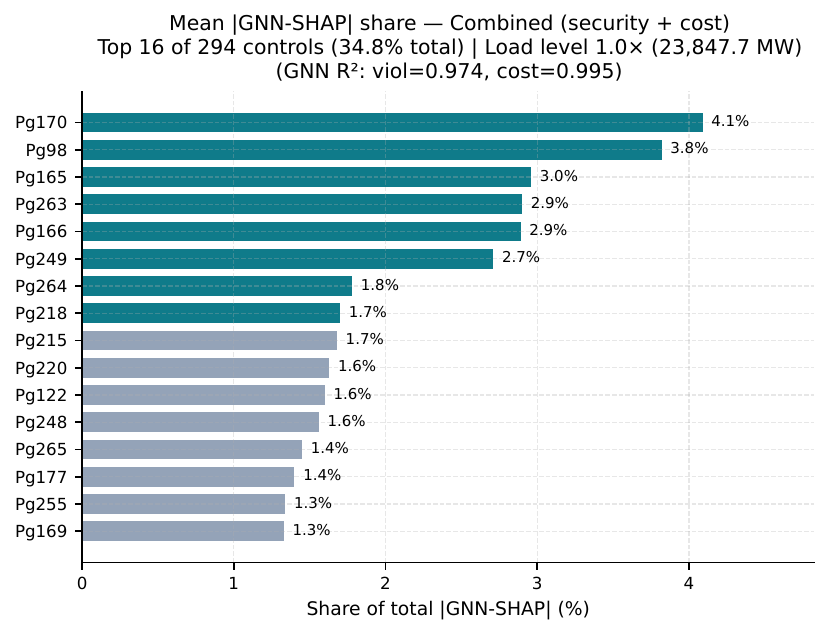}
        \caption{Combined share}
    \end{subfigure}\hfill
    \begin{subfigure}[b]{0.32\textwidth}
        \includegraphics[width=\textwidth]{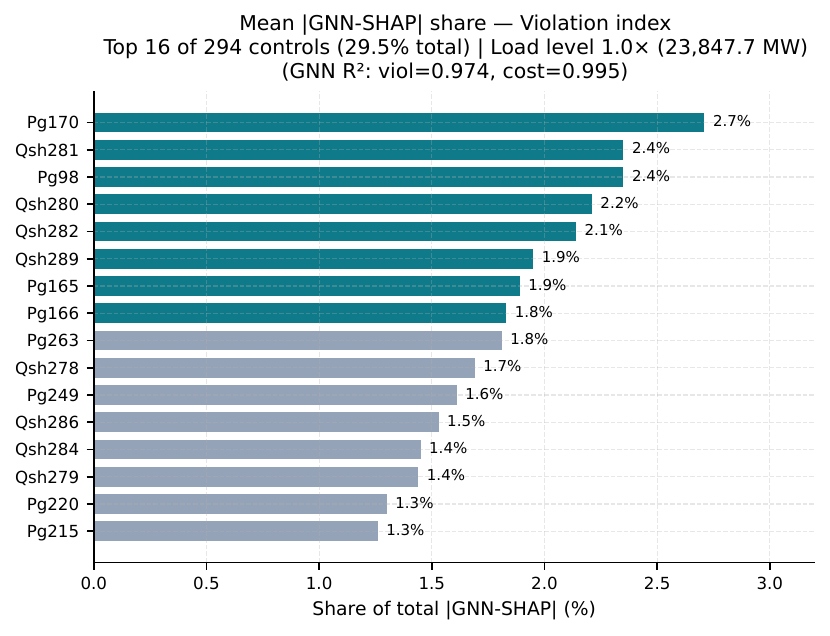}
        \caption{Violation index share}
    \end{subfigure}\hfill
    \begin{subfigure}[b]{0.32\textwidth}
        \includegraphics[width=\textwidth]{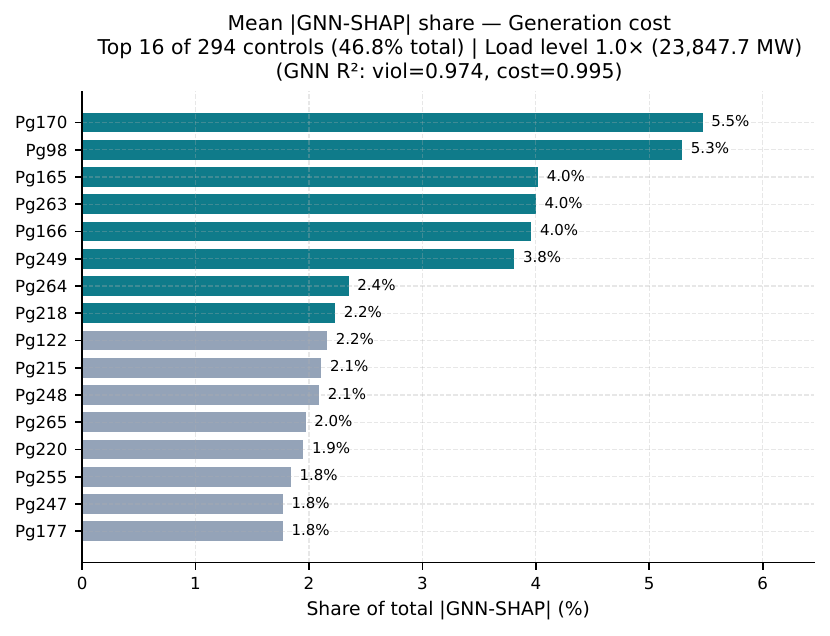}
        \caption{Generation cost share}
    \end{subfigure}
    \caption{Global GNN-SHAP importance share of the top 16 of 294 controls (34.8\% of the combined share) at Load level 1.0× (23,847.7 MW).}
    \label{fig:gnn_shap_imp_23848MW}
\end{figure}

\begin{figure}[htbp]
    \centering
    \begin{subfigure}[b]{0.49\textwidth}
        \includegraphics[width=\textwidth]{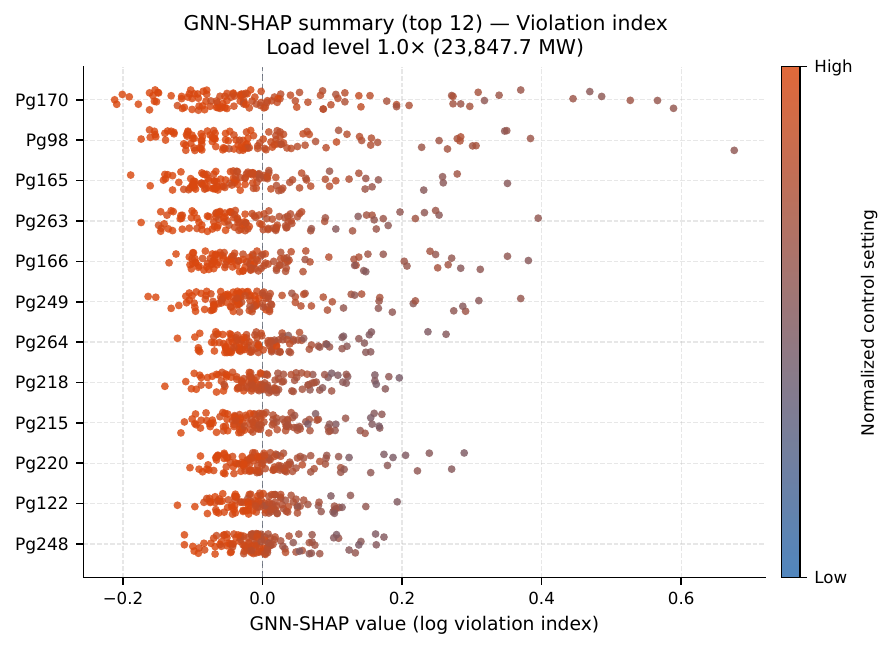}
        \caption{Violation index target}
    \end{subfigure}\hfill
    \begin{subfigure}[b]{0.49\textwidth}
        \includegraphics[width=\textwidth]{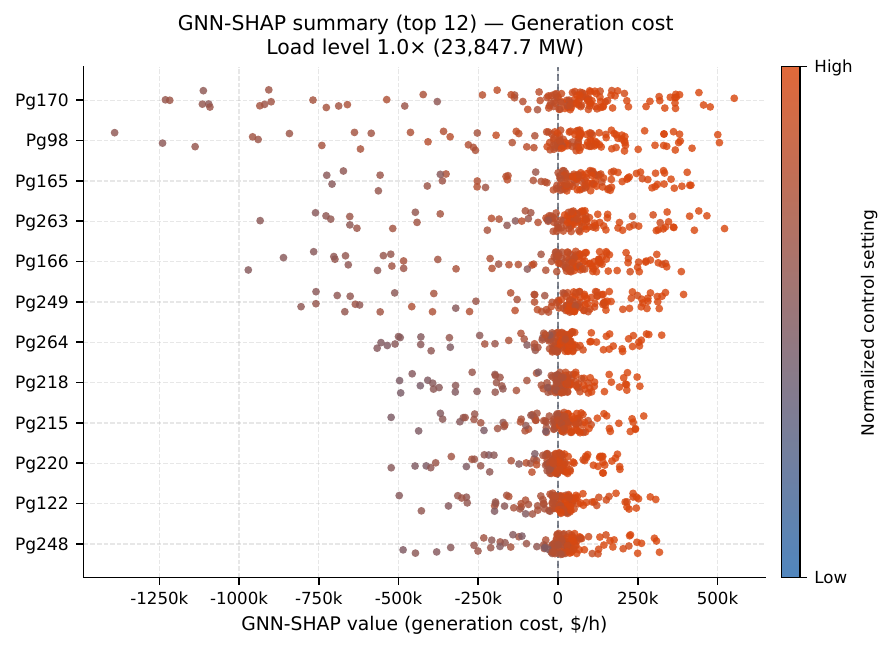}
        \caption{Generation cost target}
    \end{subfigure}
    \caption{GNN-SHAP summary (beeswarm) for the top 12 controls at Load level 1.0× (23,847.7 MW).}
    \label{fig:gnn_shap_bees_23848MW}
\end{figure}
\FloatBarrier

\begin{figure}[htbp]
    \centering
    \begin{subfigure}[b]{0.32\textwidth}
        \includegraphics[width=\textwidth]{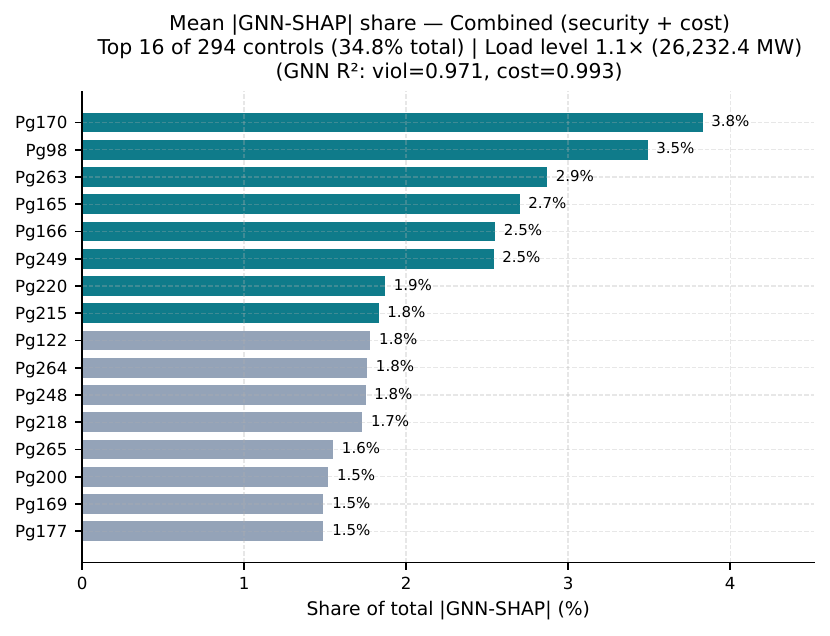}
        \caption{Combined share}
    \end{subfigure}\hfill
    \begin{subfigure}[b]{0.32\textwidth}
        \includegraphics[width=\textwidth]{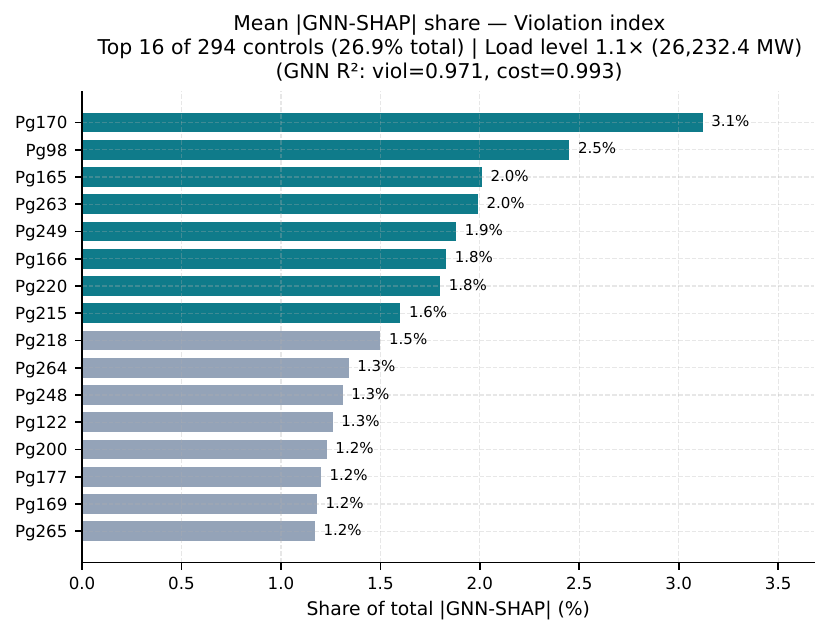}
        \caption{Violation index share}
    \end{subfigure}\hfill
    \begin{subfigure}[b]{0.32\textwidth}
        \includegraphics[width=\textwidth]{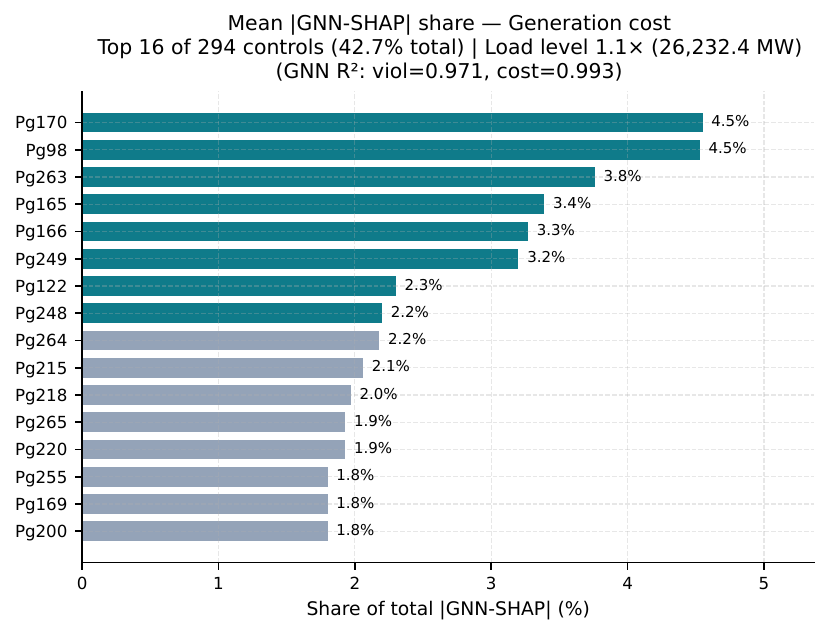}
        \caption{Generation cost share}
    \end{subfigure}
    \caption{Global GNN-SHAP importance share of the top 16 of 294 controls (34.8\% of the combined share) at Load level 1.1× (26,232.4 MW).}
    \label{fig:gnn_shap_imp_26232MW}
\end{figure}

\begin{figure}[htbp]
    \centering
    \begin{subfigure}[b]{0.49\textwidth}
        \includegraphics[width=\textwidth]{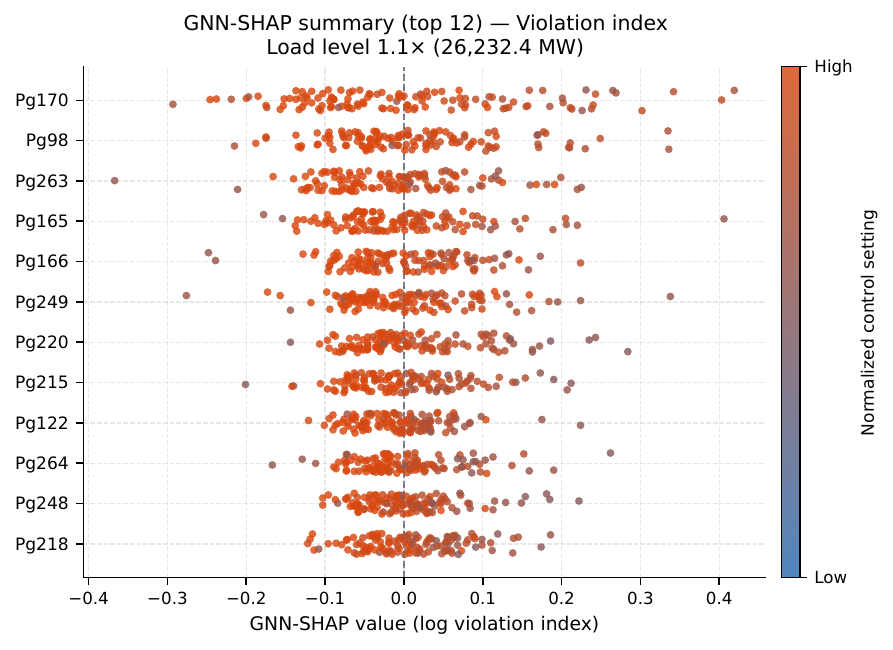}
        \caption{Violation index target}
    \end{subfigure}\hfill
    \begin{subfigure}[b]{0.49\textwidth}
        \includegraphics[width=\textwidth]{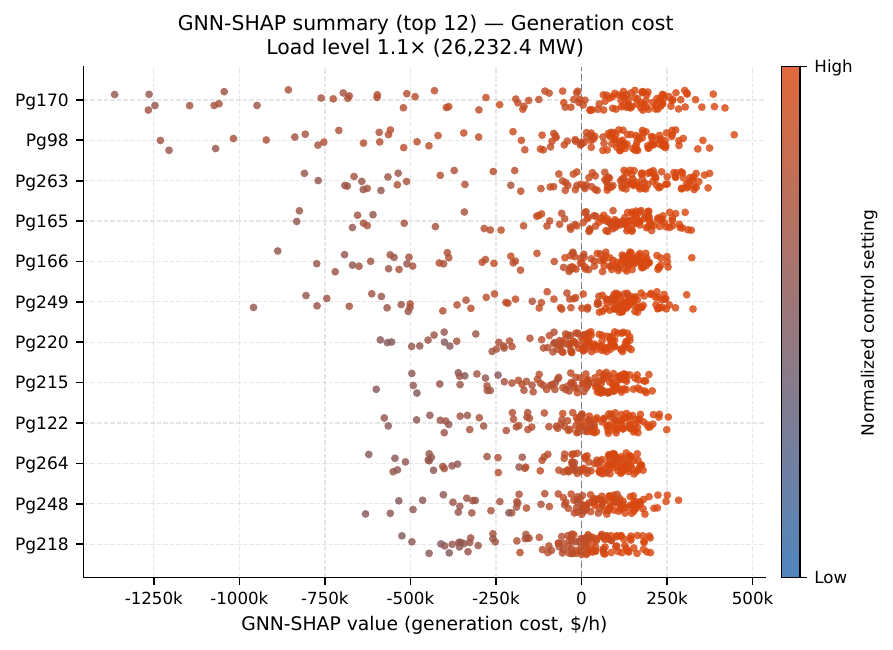}
        \caption{Generation cost target}
    \end{subfigure}
    \caption{GNN-SHAP summary (beeswarm) for the top 12 controls at Load level 1.1× (26,232.4 MW).}
    \label{fig:gnn_shap_bees_26232MW}
\end{figure}
\FloatBarrier

\begin{figure}[htbp]
    \centering
    \begin{subfigure}[b]{0.32\textwidth}
        \includegraphics[width=\textwidth]{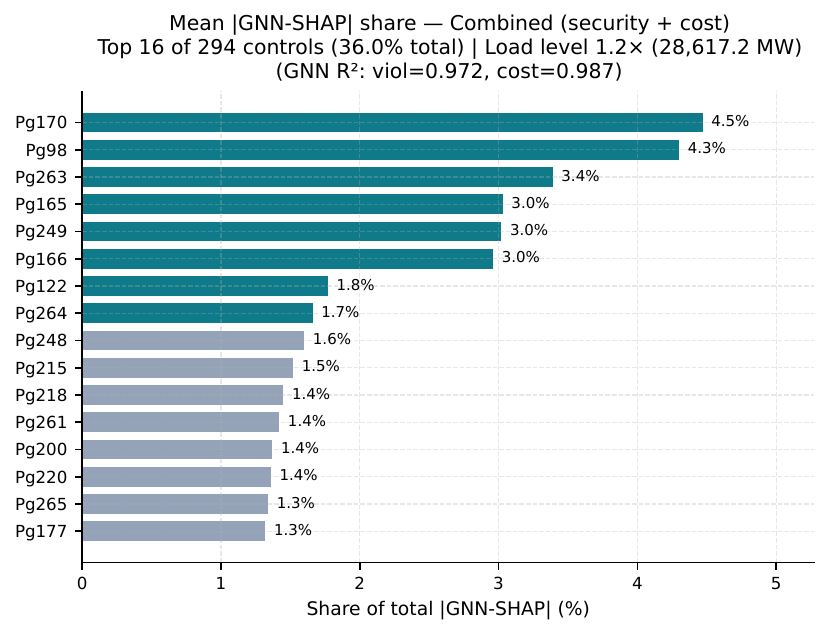}
        \caption{Combined share}
    \end{subfigure}\hfill
    \begin{subfigure}[b]{0.32\textwidth}
        \includegraphics[width=\textwidth]{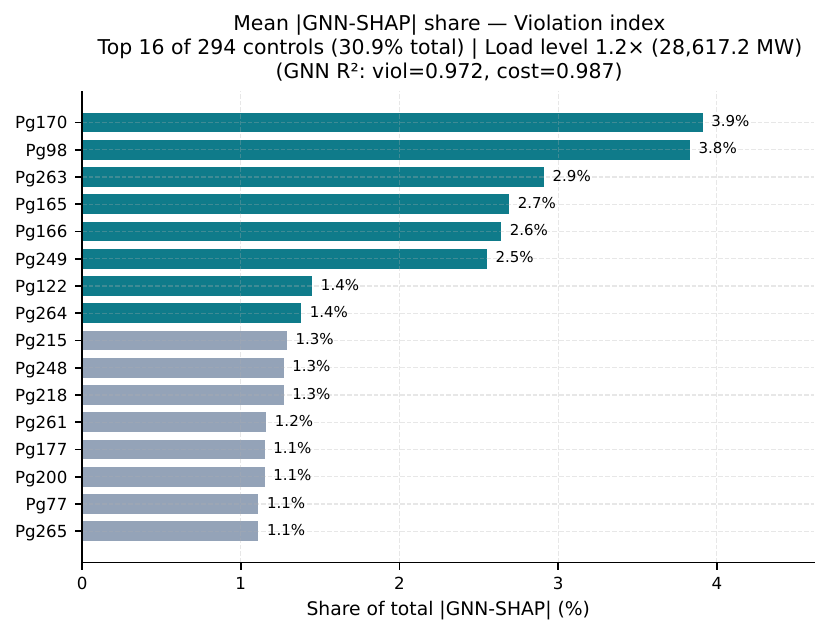}
        \caption{Violation index share}
    \end{subfigure}\hfill
    \begin{subfigure}[b]{0.32\textwidth}
        \includegraphics[width=\textwidth]{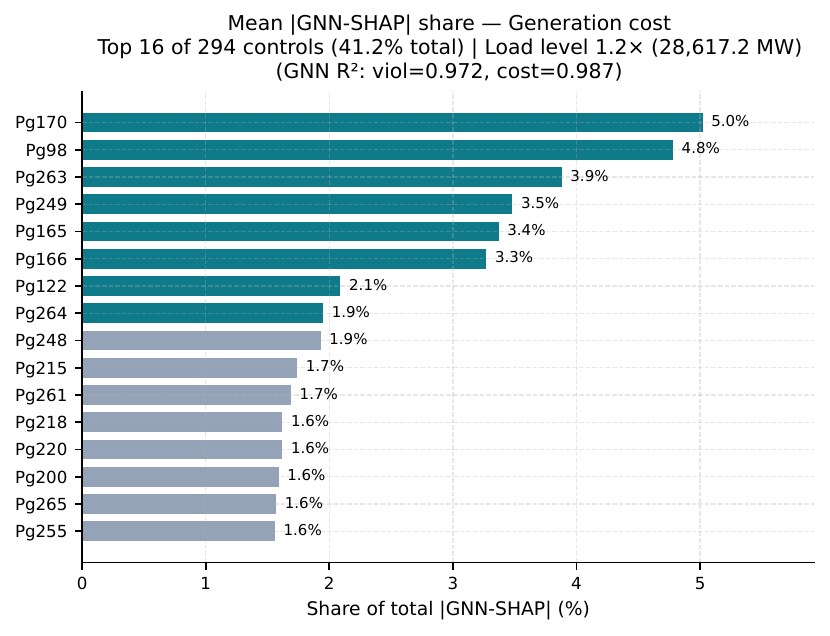}
        \caption{Generation cost share}
    \end{subfigure}
    \caption{Global GNN-SHAP importance share of the top 16 of 294 controls (36.0\% of the combined share) at Load level 1.2× (28,617.2 MW).}
    \label{fig:gnn_shap_imp_28617MW}
\end{figure}

\begin{figure}[htbp]
    \centering
    \begin{subfigure}[b]{0.49\textwidth}
        \includegraphics[width=\textwidth]{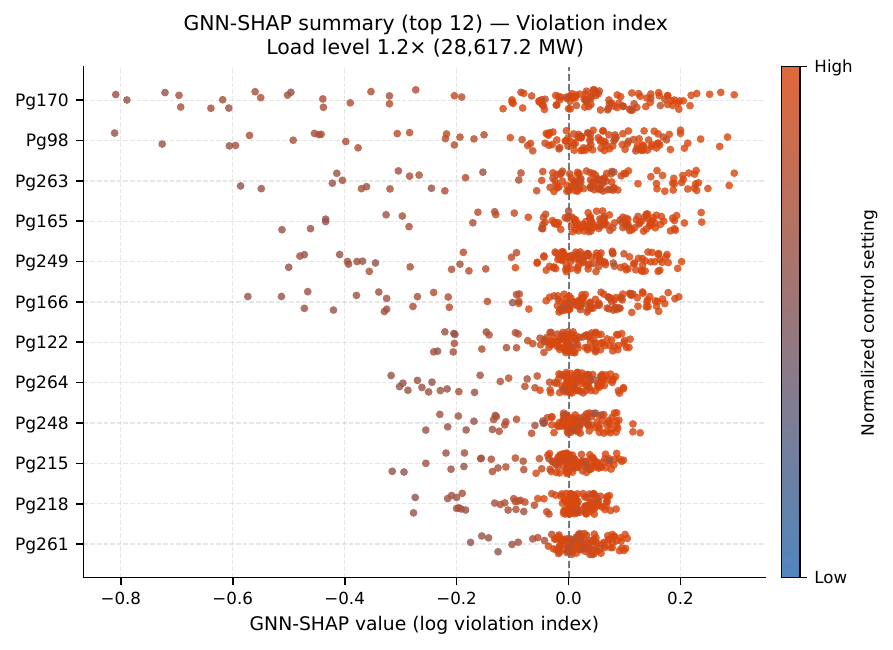}
        \caption{Violation index target}
    \end{subfigure}\hfill
    \begin{subfigure}[b]{0.49\textwidth}
        \includegraphics[width=\textwidth]{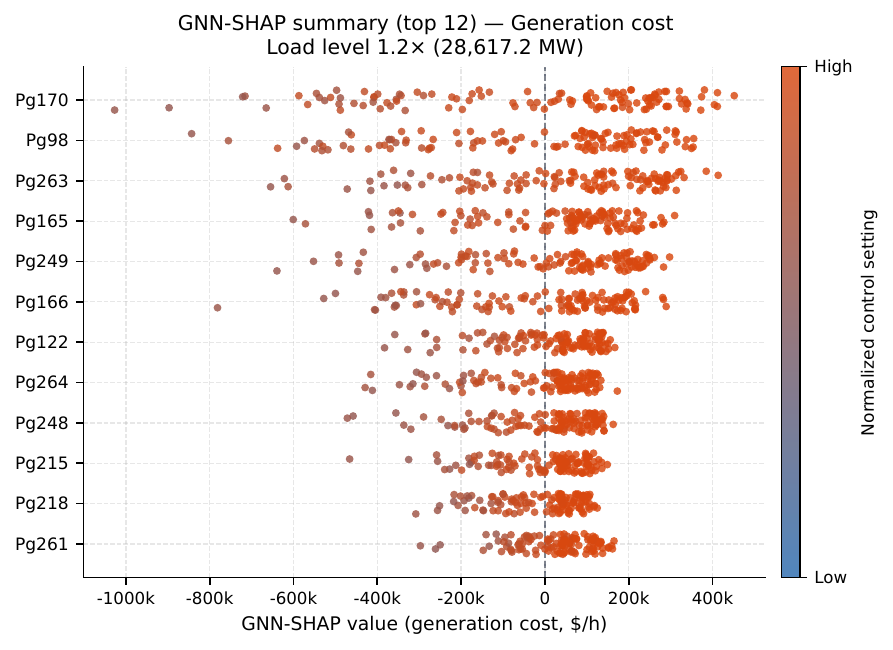}
        \caption{Generation cost target}
    \end{subfigure}
    \caption{GNN-SHAP summary (beeswarm) for the top 12 controls at Load level 1.2× (28,617.2 MW).}
    \label{fig:gnn_shap_bees_28617MW}
\end{figure}
\FloatBarrier

\subsection{Two-Stage Selection Performance: AC Sensitivity vs. GNN-Grad vs. GNN-SHAP vs. Global GNN-SHAP}
Table~\ref{tab:cross_load_summary} gives the final results. In summary, at 1.0$\times$ all four methods removed all violations with final generation costs within 0.01\% of each other (lowest: GNN-Grad, 723,790.6~\$/h); at 1.1$\times$ AC Sensitivity, GNN-Grad, and Global GNN-SHAP removed all violations with final generation costs within 0.09\% of each other (lowest: Global GNN-SHAP, 821,044.4~\$/h); at 1.2$\times$ no selective method reached feasibility; Global GNN-SHAP left the fewest violations (58; AC Sensitivity 93, GNN-Grad 127, GNN-SHAP 74).

At restricted control budgets the ordering can differ from the final one: at 1.0$\times$, GNN-Grad and GNN-SHAP lead with $k_{\text{VR}}=40$ (86 violations; range 86--87) and GNN-Grad and GNN-SHAP lead with $k_{\text{VR}}=120$ (66 violations; range 66--68); at 1.1$\times$, AC Sensitivity leads with $k_{\text{VR}}=40$ (69 violations; range 69--135) and GNN-Grad leads with $k_{\text{VR}}=120$ (47 violations; range 47--85); at 1.2$\times$, AC Sensitivity leads with $k_{\text{VR}}=40$ (203 violations; range 203--212) and AC Sensitivity leads with $k_{\text{VR}}=120$ (124 violations; range 124--160).

Relative to the best selective method, at 1.0$\times$ All-controls leaves 1 violation(s) at 720,239.8~\$/h with a 1,601.7~MW $P_g$ shift, against 0 violation(s), 723,790.6~\$/h, and 0.0~MW for GNN-Grad; at 1.1$\times$ All-controls leaves 0 violation(s) at 819,921.0~\$/h with a 1,542.3~MW $P_g$ shift, against 0 violation(s), 821,044.4~\$/h, and 943.4~MW for Global GNN-SHAP; at 1.2$\times$ All-controls leaves 43 violation(s) at 929,450.6~\$/h with a 842.1~MW $P_g$ shift, against 58 violation(s), 929,744.9~\$/h, and 428.1~MW for Global GNN-SHAP.

\begin{table}[htbp]
\centering
\caption{Cross-load summary of first violation clearance and final dispatch across three load level(s). Shift is the total absolute change of non-slack $P_g$ from the market schedule.}
\label{tab:cross_load_summary}
\resizebox{\textwidth}{!}{%
\begin{tabular}{l l c c r r r r r}
\toprule
Load & Method & Cleared Rnd & Final $k_{\text{VR}}+k_{P_g}$ & Viol. (Th.) & Cost (\$/h) & Shift (MW) & Total PFs & Time (s) \\
\midrule
1.0$\times$ & AC Sensitivity & R3 & 226+0 & 0 (0) & 723,817.9 & 0.0 & 11,337 & 504.9 \\
 & GNN-Grad & R3 & 226+0 & 0 (0) & 723,790.6 & 0.0 & 10,005 & 465.4 \\
 & GNN-SHAP & R3 & 226+0 & 0 (0) & 723,792.8 & 0.0 & 10,007 & 770.3 \\
 & Global GNN-SHAP & R3 & 226+0 & 0 (0) & 723,814.0 & 0.0 & 9,639 & 555.8 \\
 & All controls & -- & 226+68 & 1 (0) & 720,239.8 & 1,601.7 & 11,506 & 336.1 \\
\midrule
1.1$\times$ & AC Sensitivity & R4 & 226+30 & 0 (0) & 821,673.0 & 971.0 & 22,086 & 827.3 \\
 & GNN-Grad & R4 & 226+30 & 0 (0) & 821,747.2 & 1,057.6 & 21,188 & 780.7 \\
 & GNN-SHAP & -- & 226+30 & 2 (0) & 821,706.6 & 1,099.6 & 21,159 & 1250.6 \\
 & Global GNN-SHAP & R5 & 226+30 & 0 (0) & 821,044.4 & 943.4 & 19,995 & 723.5 \\
 & All controls & -- & 226+68 & 0 (0) & 819,921.0 & 1,542.3 & 22,126 & 612.4 \\
\midrule
1.2$\times$ & AC Sensitivity & -- & 226+30 & 93 (48) & 936,999.9 & 3.9 & 24,361 & 1020.4 \\
 & GNN-Grad & -- & 226+30 & 127 (56) & 940,027.5 & 46.8 & 22,915 & 1308.1 \\
 & GNN-SHAP & -- & 226+30 & 74 (28) & 931,758.7 & 338.3 & 21,246 & 1643.3 \\
 & Global GNN-SHAP & -- & 226+30 & 58 (28) & 929,744.9 & 428.1 & 17,938 & 695.5 \\
 & All controls & -- & 226+68 & 43 (18) & 929,450.6 & 842.1 & 24,555 & 828.1 \\
\bottomrule
\end{tabular}}
\end{table}
\FloatBarrier

\subsubsection{Load level 1.0× (23,847.7 MW)}
Starting from 87 violations (thermal 0) at the market-anchored dispatch for Load level 1.0× (23,847.7 MW): AC Sensitivity reached 0 violation(s) (thermal 0) in Round~3 (Stage~1: $k_{\text{VR}}=226$, $k_{P_g}=0$, 68/68 $P_g$ frozen, 0.0~MW shift) at 723,817.9~\$/h (11337 PFs, 504.9~s); GNN-Grad reached 0 violation(s) (thermal 0) in Round~3 (Stage~1: $k_{\text{VR}}=226$, $k_{P_g}=0$, 68/68 $P_g$ frozen, 0.0~MW shift) at 723,790.6~\$/h (10005 PFs, 465.4~s); GNN-SHAP reached 0 violation(s) (thermal 0) in Round~3 (Stage~1: $k_{\text{VR}}=226$, $k_{P_g}=0$, 68/68 $P_g$ frozen, 0.0~MW shift) at 723,792.8~\$/h (10007 PFs, 770.3~s); Global GNN-SHAP reached 0 violation(s) (thermal 0) in Round~3 (Stage~1: $k_{\text{VR}}=226$, $k_{P_g}=0$, 68/68 $P_g$ frozen, 0.0~MW shift) at 723,814.0~\$/h (9639 PFs, 555.8~s). Full-space optimization over all 294 controls (0 $P_g$ frozen) yielded 1 violation(s) (thermal 0) at 720,239.8~\$/h (1601.7~MW shift, 11506 PFs, 336.1~s).

\begin{figure}[htbp]
    \centering
    \begin{subfigure}[b]{0.32\textwidth}
        \includegraphics[width=\textwidth]{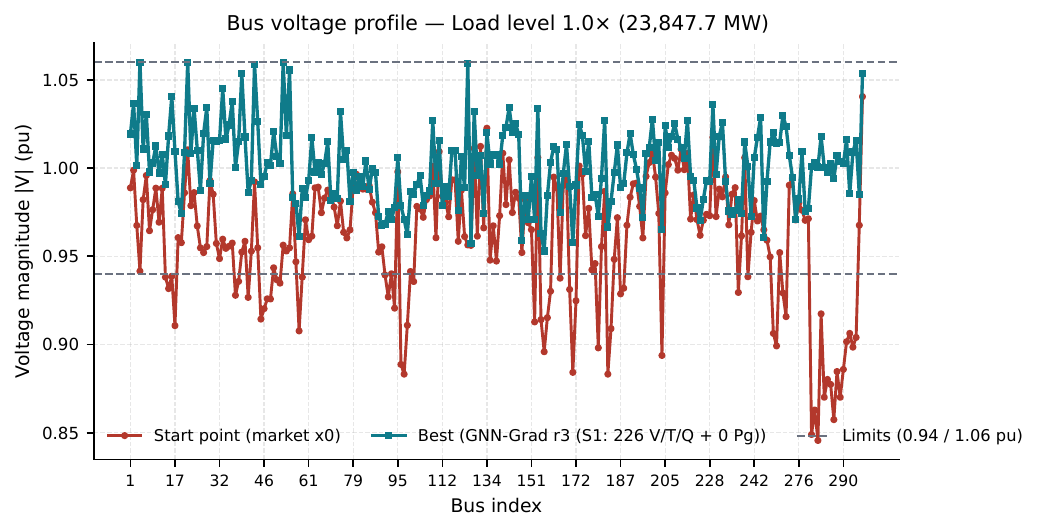}
        \caption{Voltage profile (GNN-Grad r3 (S1: 226 V/T/Q + 0 Pg))}
    \end{subfigure}\hfill
    \begin{subfigure}[b]{0.32\textwidth}
        \includegraphics[width=\textwidth]{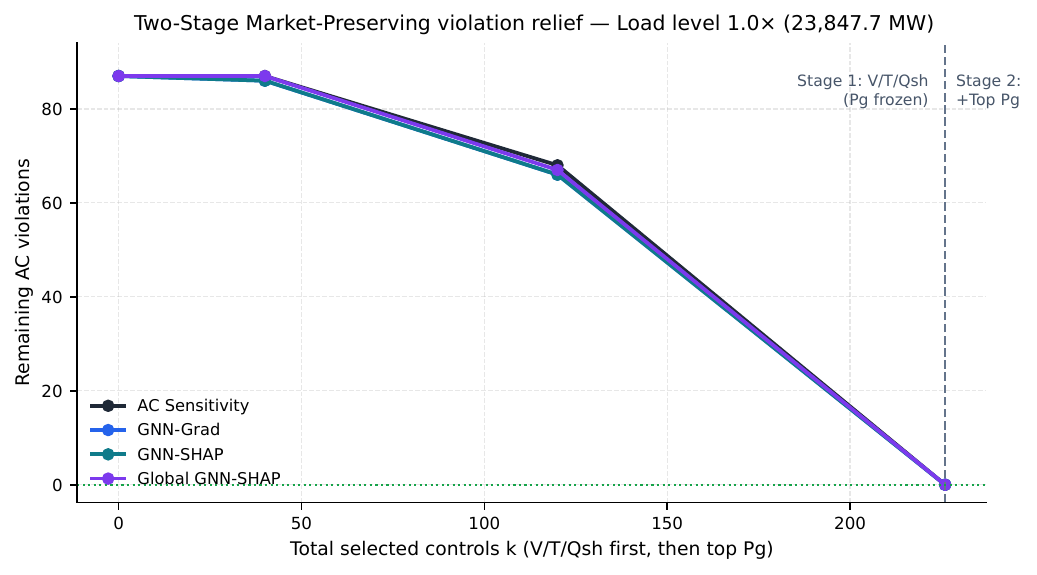}
        \caption{Violation relief}
    \end{subfigure}\hfill
    \begin{subfigure}[b]{0.32\textwidth}
        \includegraphics[width=\textwidth]{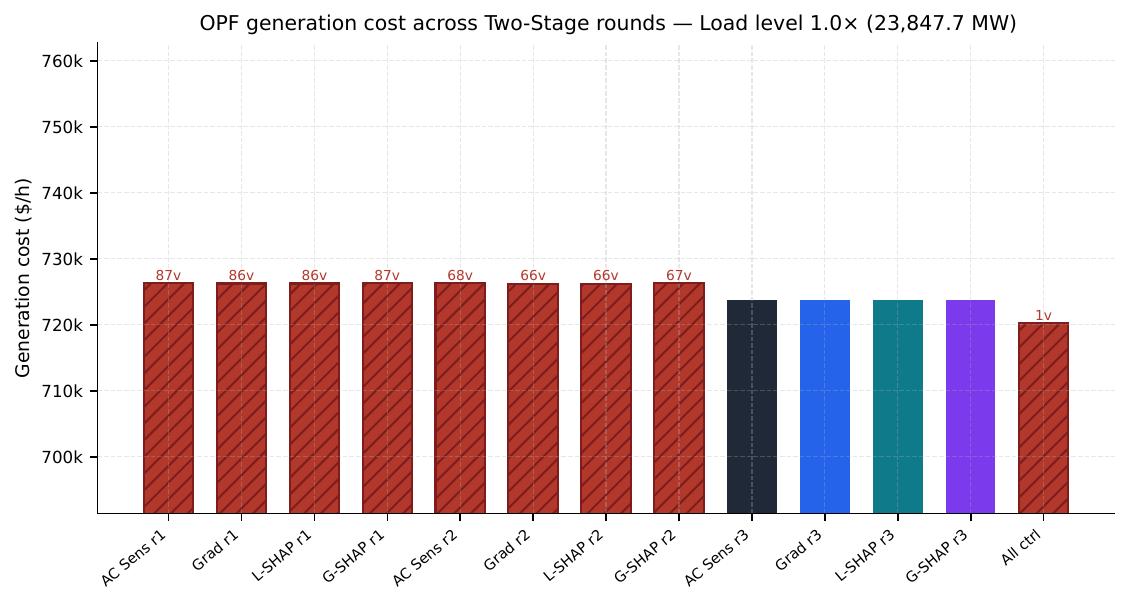}
        \caption{Generation cost}
    \end{subfigure}
    \caption{Voltage profile, two-stage violation relief, and generation cost at Load level 1.0× (23,847.7 MW).}
    \label{fig:ov_23848MW}
\end{figure}

\begin{figure}[htbp]
    \centering
    \includegraphics[width=0.62\textwidth]{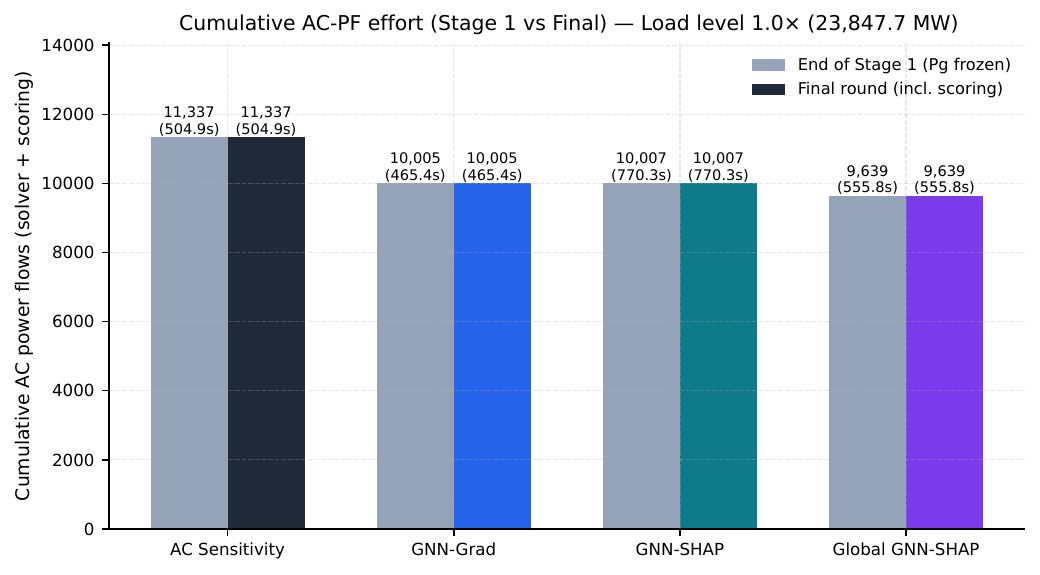}
    \caption{Computational effort comparison at Load level 1.0× (23,847.7 MW).}
    \label{fig:effort_23848MW}
\end{figure}

\begin{table}[htbp]
\centering
\caption{Cost (\$/h) and remaining violations by round at Load level 1.0× (23,847.7 MW).}
\label{tab:cmp_23848MW}
\resizebox{\textwidth}{!}{%
\begin{tabular}{l c c c c}
\toprule
Round ($k_{\text{VR}}+k_{P_g}$) & AC Sensitivity & GNN-Grad & GNN-SHAP & Global GNN-SHAP \\
\midrule
1 (40+0) & 726,324.7 (87) & 726,263.7 (86) & 726,262.3 (86) & 726,324.5 (87) \\
2 (120+0) & 726,278.5 (68) & 726,219.0 (66) & 726,222.5 (66) & 726,277.1 (67) \\
3 (226+0) & 723,817.9 (0) & 723,790.6 (0) & 723,792.8 (0) & 723,814.0 (0) \\
\bottomrule
\end{tabular}}
\end{table}

\begin{table}[htbp]
\centering
\caption{Detailed round-by-round performance at Load level 1.0× (23,847.7 MW).}
\label{tab:runs_23848MW}
\resizebox{\textwidth}{!}{%
\begin{tabular}{l c c r r r r r r r}
\toprule
Method & Rnd & Stage & $k_{\text{VR}}+k_{P_g}$ & Viol. & Thermal & Cost (\$/h) & Shift (MW) & Total PFs & Time (s) \\
\midrule
AC Sensitivity & 1 & 1 & 40+0 & 87 & 0 & 726,324.7 & 0.0 & 1,848 & 58.3 \\
AC Sensitivity & 2 & 1 & 120+0 & 68 & 0 & 726,278.5 & 0.0 & 6,342 & 365.8 \\
AC Sensitivity & 3 & 1 & 226+0 & 0 & 0 & 723,817.9 & 0.0 & 11,337 & 504.9 \\
GNN-Grad & 1 & 1 & 40+0 & 86 & 0 & 726,263.7 & 0.0 & 903 & 28.9 \\
GNN-Grad & 2 & 1 & 120+0 & 66 & 0 & 726,219.0 & 0.0 & 5,010 & 326.6 \\
GNN-Grad & 3 & 1 & 226+0 & 0 & 0 & 723,790.6 & 0.0 & 10,005 & 465.4 \\
GNN-SHAP & 1 & 1 & 40+0 & 86 & 0 & 726,262.3 & 0.0 & 903 & 117.9 \\
GNN-SHAP & 2 & 1 & 120+0 & 66 & 0 & 726,222.5 & 0.0 & 5,012 & 538.7 \\
GNN-SHAP & 3 & 1 & 226+0 & 0 & 0 & 723,792.8 & 0.0 & 10,007 & 770.3 \\
Global GNN-SHAP & 1 & 1 & 40+0 & 87 & 0 & 726,324.5 & 0.0 & 523 & 101.2 \\
Global GNN-SHAP & 2 & 1 & 120+0 & 67 & 0 & 726,277.1 & 0.0 & 4,644 & 416.9 \\
Global GNN-SHAP & 3 & 1 & 226+0 & 0 & 0 & 723,814.0 & 0.0 & 9,639 & 555.8 \\
\midrule
All controls & 1 & Full & 226+68 & 1 & 0 & 720,239.8 & 1,601.7 & 11,506 & 336.1 \\
\bottomrule
\end{tabular}}
\end{table}
\FloatBarrier

\subsubsection{Load level 1.1× (26,232.4 MW)}
Starting from 135 violations (thermal 20) at the market-anchored dispatch for Load level 1.1× (26,232.4 MW): AC Sensitivity reached 0 violation(s) (thermal 0) in Round~5 (Stage~2: $k_{\text{VR}}=226$, $k_{P_g}=30$, 38/68 $P_g$ frozen, 971.0~MW shift) at 821,673.0~\$/h (22086 PFs, 827.3~s); GNN-Grad reached 0 violation(s) (thermal 0) in Round~5 (Stage~2: $k_{\text{VR}}=226$, $k_{P_g}=30$, 38/68 $P_g$ frozen, 1057.6~MW shift) at 821,747.2~\$/h (21188 PFs, 780.7~s); GNN-SHAP reached 2 violation(s) (thermal 0) in Round~5 (Stage~2: $k_{\text{VR}}=226$, $k_{P_g}=30$, 38/68 $P_g$ frozen, 1099.6~MW shift) at 821,706.6~\$/h (21159 PFs, 1250.6~s); Global GNN-SHAP reached 0 violation(s) (thermal 0) in Round~5 (Stage~2: $k_{\text{VR}}=226$, $k_{P_g}=30$, 38/68 $P_g$ frozen, 943.4~MW shift) at 821,044.4~\$/h (19995 PFs, 723.5~s). Full-space optimization over all 294 controls (0 $P_g$ frozen) yielded 0 violation(s) (thermal 0) at 819,921.0~\$/h (1542.3~MW shift, 22126 PFs, 612.4~s).

\begin{figure}[htbp]
    \centering
    \begin{subfigure}[b]{0.32\textwidth}
        \includegraphics[width=\textwidth]{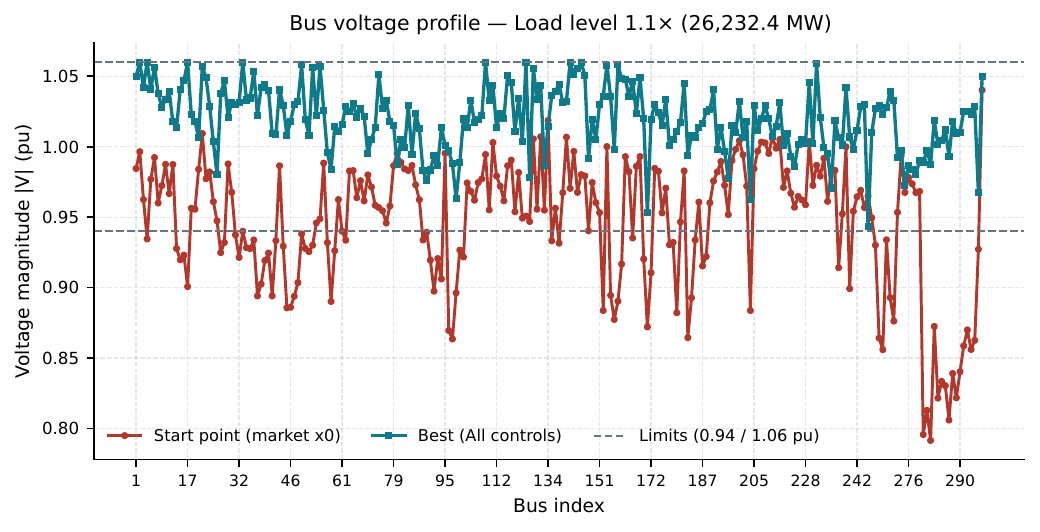}
        \caption{Voltage profile (All controls)}
    \end{subfigure}\hfill
    \begin{subfigure}[b]{0.32\textwidth}
        \includegraphics[width=\textwidth]{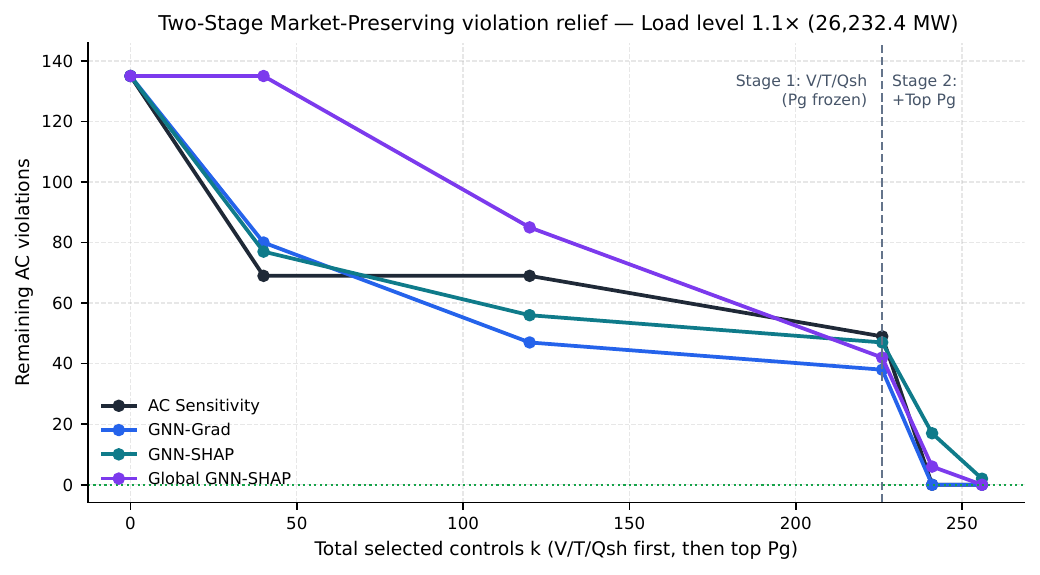}
        \caption{Violation relief}
    \end{subfigure}\hfill
    \begin{subfigure}[b]{0.32\textwidth}
        \includegraphics[width=\textwidth]{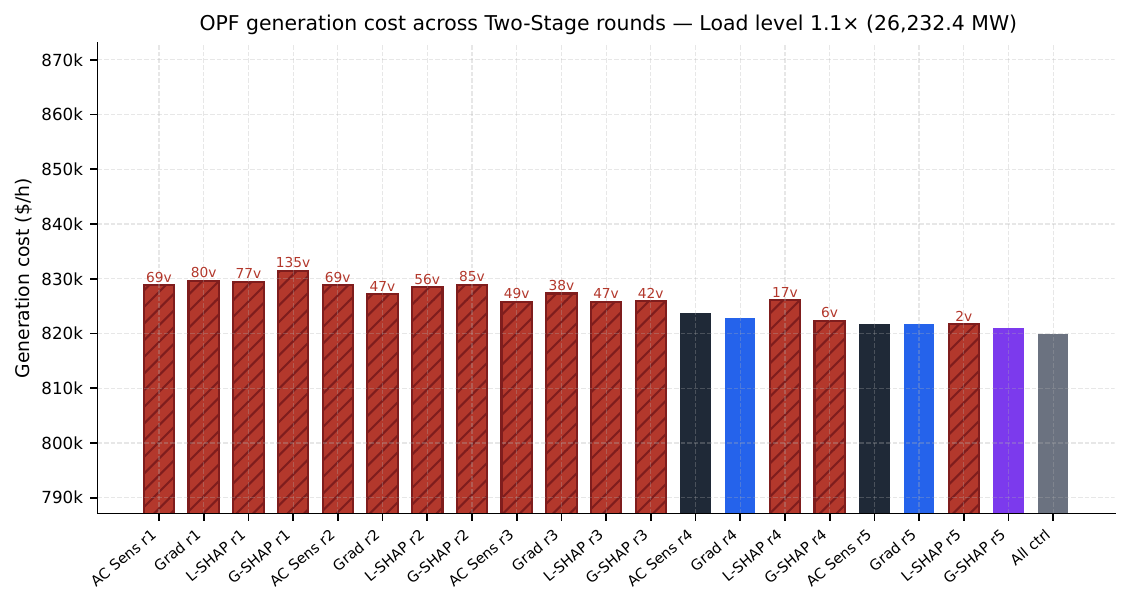}
        \caption{Generation cost}
    \end{subfigure}
    \caption{Voltage profile, two-stage violation relief, and generation cost at Load level 1.1× (26,232.4 MW).}
    \label{fig:ov_26232MW}
\end{figure}

\begin{figure}[htbp]
    \centering
    \includegraphics[width=0.62\textwidth]{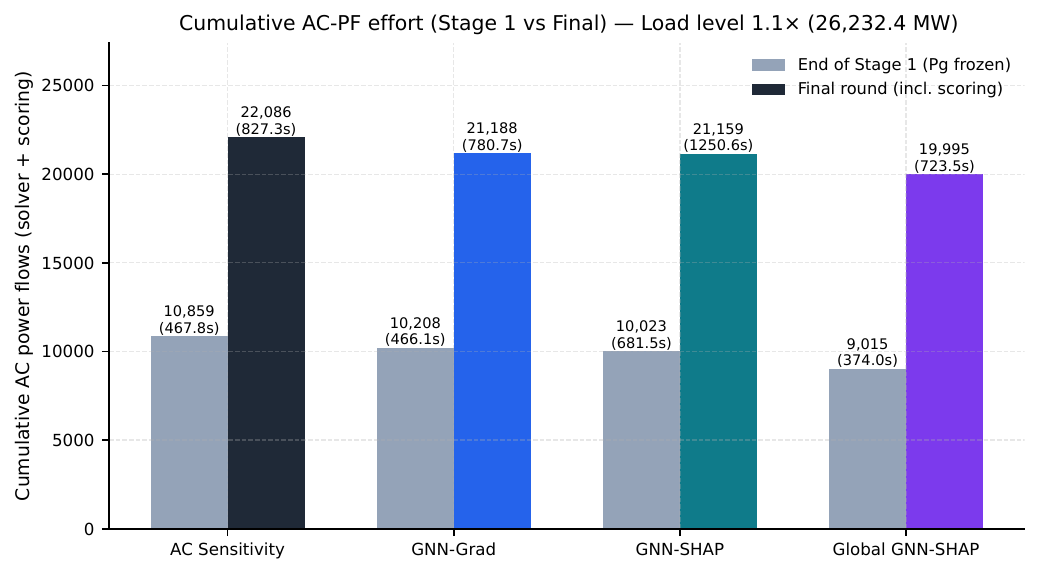}
    \caption{Computational effort comparison at Load level 1.1× (26,232.4 MW).}
    \label{fig:effort_26232MW}
\end{figure}

\begin{table}[htbp]
\centering
\caption{Cost (\$/h) and remaining violations by round at Load level 1.1× (26,232.4 MW).}
\label{tab:cmp_26232MW}
\resizebox{\textwidth}{!}{%
\begin{tabular}{l c c c c}
\toprule
Round ($k_{\text{VR}}+k_{P_g}$) & AC Sensitivity & GNN-Grad & GNN-SHAP & Global GNN-SHAP \\
\midrule
1 (40+0) & 828,832.5 (69) & 829,652.3 (80) & 829,391.9 (77) & 831,424.2 (135) \\
2 (120+0) & 828,785.2 (69) & 827,194.8 (47) & 828,429.2 (56) & 828,912.5 (85) \\
3 (226+0) & 825,808.5 (49) & 827,294.4 (38) & 825,784.1 (47) & 825,851.1 (42) \\
4 (226+15) & 823,660.3 (0) & 822,787.0 (0) & 826,047.5 (17) & 822,346.3 (6) \\
5 (226+30) & 821,673.0 (0) & 821,747.2 (0) & 821,706.6 (2) & 821,044.4 (0) \\
\bottomrule
\end{tabular}}
\end{table}

\begin{table}[htbp]
\centering
\caption{Detailed round-by-round performance at Load level 1.1× (26,232.4 MW).}
\label{tab:runs_26232MW}
\resizebox{\textwidth}{!}{%
\begin{tabular}{l c c r r r r r r r}
\toprule
Method & Rnd & Stage & $k_{\text{VR}}+k_{P_g}$ & Viol. & Thermal & Cost (\$/h) & Shift (MW) & Total PFs & Time (s) \\
\midrule
AC Sensitivity & 1 & 1 & 40+0 & 69 & 17 & 828,832.5 & 0.0 & 1,356 & 41.3 \\
AC Sensitivity & 2 & 1 & 120+0 & 69 & 16 & 828,785.2 & 0.0 & 5,844 & 302.4 \\
AC Sensitivity & 3 & 1 & 226+0 & 49 & 11 & 825,808.5 & 0.0 & 10,859 & 467.8 \\
AC Sensitivity & 4 & 2 & 226+15 & 0 & 0 & 823,660.3 & 754.3 & 16,324 & 651.0 \\
AC Sensitivity & 5 & 2 & 226+30 & 0 & 0 & 821,673.0 & 971.0 & 22,086 & 827.3 \\
GNN-Grad & 1 & 1 & 40+0 & 80 & 10 & 829,652.3 & 0.0 & 934 & 32.9 \\
GNN-Grad & 2 & 1 & 120+0 & 47 & 11 & 827,194.8 & 0.0 & 3,679 & 119.1 \\
GNN-Grad & 3 & 1 & 226+0 & 38 & 10 & 827,294.4 & 0.0 & 10,208 & 466.1 \\
GNN-Grad & 4 & 2 & 226+15 & 0 & 0 & 822,787.0 & 672.8 & 15,533 & 622.0 \\
GNN-Grad & 5 & 2 & 226+30 & 0 & 0 & 821,747.2 & 1,057.6 & 21,188 & 780.7 \\
GNN-SHAP & 1 & 1 & 40+0 & 77 & 11 & 829,391.9 & 0.0 & 903 & 128.4 \\
GNN-SHAP & 2 & 1 & 120+0 & 56 & 11 & 828,429.2 & 0.0 & 5,008 & 364.8 \\
GNN-SHAP & 3 & 1 & 226+0 & 47 & 9 & 825,784.1 & 0.0 & 10,023 & 681.5 \\
GNN-SHAP & 4 & 2 & 226+15 & 17 & 1 & 826,047.5 & 647.2 & 15,504 & 983.3 \\
GNN-SHAP & 5 & 2 & 226+30 & 2 & 0 & 821,706.6 & 1,099.6 & 21,159 & 1250.6 \\
Global GNN-SHAP & 1 & 1 & 40+0 & 135 & 20 & 831,424.2 & 0.0 & 1,177 & 118.1 \\
Global GNN-SHAP & 2 & 1 & 120+0 & 85 & 14 & 828,912.5 & 0.0 & 4,001 & 205.6 \\
Global GNN-SHAP & 3 & 1 & 226+0 & 42 & 9 & 825,851.1 & 0.0 & 9,015 & 374.0 \\
Global GNN-SHAP & 4 & 2 & 226+15 & 6 & 0 & 822,346.3 & 654.2 & 14,340 & 537.2 \\
Global GNN-SHAP & 5 & 2 & 226+30 & 0 & 0 & 821,044.4 & 943.4 & 19,995 & 723.5 \\
\midrule
All controls & 1 & Full & 226+68 & 0 & 0 & 819,921.0 & 1,542.3 & 22,126 & 612.4 \\
\bottomrule
\end{tabular}}
\end{table}
\FloatBarrier

\subsubsection{Load level 1.2× (28,617.2 MW)}
Starting from 212 violations (thermal 77) at the market-anchored dispatch for Load level 1.2× (28,617.2 MW): AC Sensitivity reached 93 violation(s) (thermal 48) in Round~5 (Stage~2: $k_{\text{VR}}=226$, $k_{P_g}=30$, 38/68 $P_g$ frozen, 3.9~MW shift) at 936,999.9~\$/h (24361 PFs, 1020.4~s); GNN-Grad reached 127 violation(s) (thermal 56) in Round~5 (Stage~2: $k_{\text{VR}}=226$, $k_{P_g}=30$, 38/68 $P_g$ frozen, 46.8~MW shift) at 940,027.5~\$/h (22915 PFs, 1308.1~s); GNN-SHAP reached 74 violation(s) (thermal 28) in Round~5 (Stage~2: $k_{\text{VR}}=226$, $k_{P_g}=30$, 38/68 $P_g$ frozen, 338.3~MW shift) at 931,758.7~\$/h (21246 PFs, 1643.3~s); Global GNN-SHAP reached 58 violation(s) (thermal 28) in Round~5 (Stage~2: $k_{\text{VR}}=226$, $k_{P_g}=30$, 38/68 $P_g$ frozen, 428.1~MW shift) at 929,744.9~\$/h (17938 PFs, 695.5~s). Full-space optimization over all 294 controls (0 $P_g$ frozen) yielded 43 violation(s) (thermal 18) at 929,450.6~\$/h (842.1~MW shift, 24555 PFs, 828.1~s).

\begin{figure}[htbp]
    \centering
    \begin{subfigure}[b]{0.32\textwidth}
        \includegraphics[width=\textwidth]{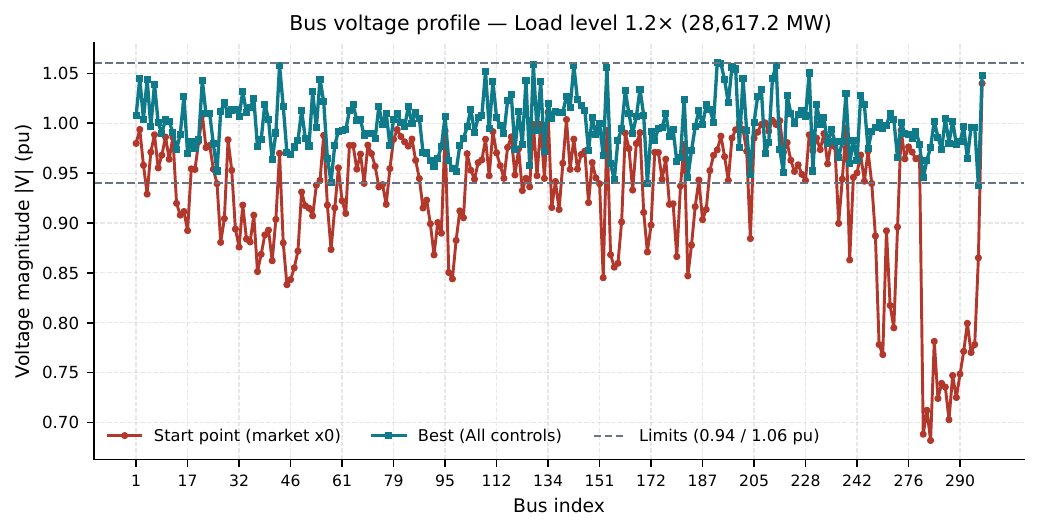}
        \caption{Voltage profile (All controls)}
    \end{subfigure}\hfill
    \begin{subfigure}[b]{0.32\textwidth}
        \includegraphics[width=\textwidth]{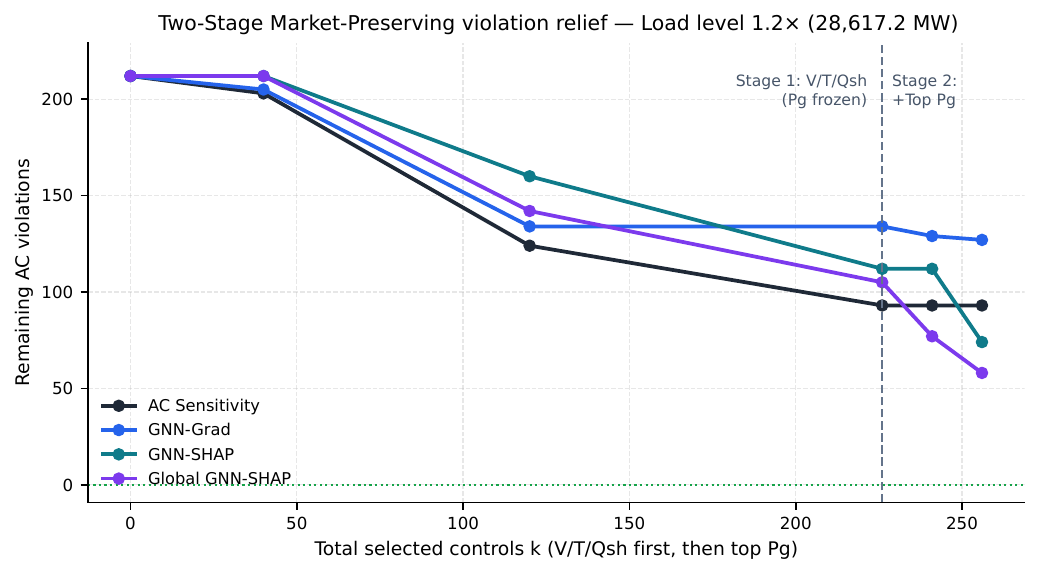}
        \caption{Violation relief}
    \end{subfigure}\hfill
    \begin{subfigure}[b]{0.32\textwidth}
        \includegraphics[width=\textwidth]{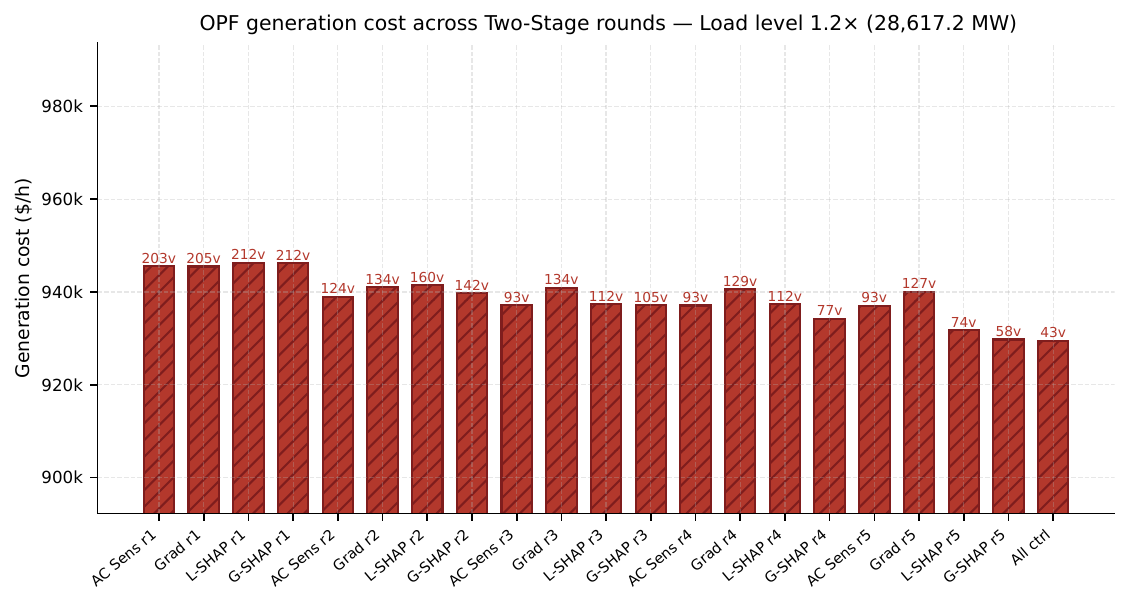}
        \caption{Generation cost}
    \end{subfigure}
    \caption{Voltage profile, two-stage violation relief, and generation cost at Load level 1.2× (28,617.2 MW).}
    \label{fig:ov_28617MW}
\end{figure}

\begin{figure}[htbp]
    \centering
    \includegraphics[width=0.62\textwidth]{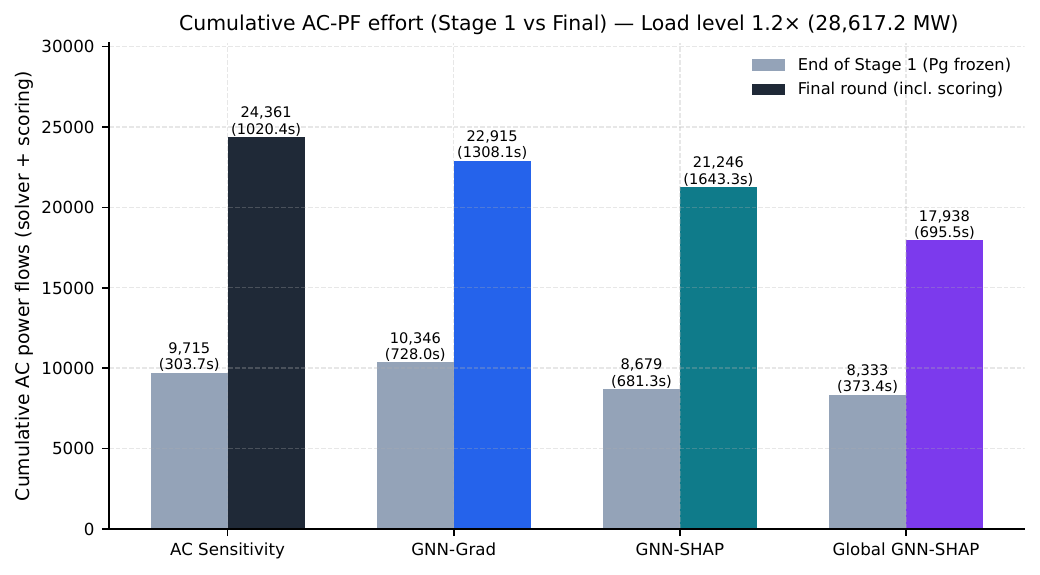}
    \caption{Computational effort comparison at Load level 1.2× (28,617.2 MW).}
    \label{fig:effort_28617MW}
\end{figure}

\begin{table}[htbp]
\centering
\caption{Cost (\$/h) and remaining violations by round at Load level 1.2× (28,617.2 MW).}
\label{tab:cmp_28617MW}
\resizebox{\textwidth}{!}{%
\begin{tabular}{l c c c c}
\toprule
Round ($k_{\text{VR}}+k_{P_g}$) & AC Sensitivity & GNN-Grad & GNN-SHAP & Global GNN-SHAP \\
\midrule
1 (40+0) & 945,557.2 (203) & 945,474.4 (205) & 946,265.0 (212) & 946,142.5 (212) \\
2 (120+0) & 938,940.8 (124) & 940,979.4 (134) & 941,397.4 (160) & 939,687.1 (142) \\
3 (226+0) & 937,100.8 (93) & 940,897.5 (134) & 937,363.5 (112) & 937,159.0 (105) \\
4 (226+15) & 937,083.2 (93) & 940,563.8 (129) & 937,363.4 (112) & 934,244.1 (77) \\
5 (226+30) & 936,999.9 (93) & 940,027.5 (127) & 931,758.7 (74) & 929,744.9 (58) \\
\bottomrule
\end{tabular}}
\end{table}

\begin{table}[htbp]
\centering
\caption{Detailed round-by-round performance at Load level 1.2× (28,617.2 MW).}
\label{tab:runs_28617MW}
\resizebox{\textwidth}{!}{%
\begin{tabular}{l c c r r r r r r r}
\toprule
Method & Rnd & Stage & $k_{\text{VR}}+k_{P_g}$ & Viol. & Thermal & Cost (\$/h) & Shift (MW) & Total PFs & Time (s) \\
\midrule
AC Sensitivity & 1 & 1 & 40+0 & 203 & 75 & 945,557.2 & 0.0 & 1,422 & 40.4 \\
AC Sensitivity & 2 & 1 & 120+0 & 124 & 51 & 938,940.8 & 0.0 & 4,599 & 134.6 \\
AC Sensitivity & 3 & 1 & 226+0 & 93 & 48 & 937,100.8 & 0.0 & 9,715 & 303.7 \\
AC Sensitivity & 4 & 2 & 226+15 & 93 & 48 & 937,083.2 & 0.8 & 16,888 & 653.8 \\
AC Sensitivity & 5 & 2 & 226+30 & 93 & 48 & 936,999.9 & 3.9 & 24,361 & 1020.4 \\
GNN-Grad & 1 & 1 & 40+0 & 205 & 74 & 945,474.4 & 0.0 & 929 & 38.0 \\
GNN-Grad & 2 & 1 & 120+0 & 134 & 57 & 940,979.4 & 0.0 & 3,674 & 135.7 \\
GNN-Grad & 3 & 1 & 226+0 & 134 & 57 & 940,897.5 & 0.0 & 10,346 & 728.0 \\
GNN-Grad & 4 & 2 & 226+15 & 129 & 57 & 940,563.8 & 4.5 & 17,340 & 1119.3 \\
GNN-Grad & 5 & 2 & 226+30 & 127 & 56 & 940,027.5 & 46.8 & 22,915 & 1308.1 \\
GNN-SHAP & 1 & 1 & 40+0 & 212 & 77 & 946,265.0 & 0.0 & 856 & 134.0 \\
GNN-SHAP & 2 & 1 & 120+0 & 160 & 63 & 941,397.4 & 0.0 & 3,594 & 384.0 \\
GNN-SHAP & 3 & 1 & 226+0 & 112 & 53 & 937,363.5 & 0.0 & 8,679 & 681.3 \\
GNN-SHAP & 4 & 2 & 226+15 & 112 & 53 & 937,363.4 & 0.0 & 15,456 & 1320.4 \\
GNN-SHAP & 5 & 2 & 226+30 & 74 & 28 & 931,758.7 & 338.3 & 21,246 & 1643.3 \\
Global GNN-SHAP & 1 & 1 & 40+0 & 212 & 77 & 946,142.5 & 0.0 & 523 & 113.3 \\
Global GNN-SHAP & 2 & 1 & 120+0 & 142 & 54 & 939,687.1 & 0.0 & 3,260 & 207.6 \\
Global GNN-SHAP & 3 & 1 & 226+0 & 105 & 51 & 937,159.0 & 0.0 & 8,333 & 373.4 \\
Global GNN-SHAP & 4 & 2 & 226+15 & 77 & 41 & 934,244.1 & 66.9 & 13,676 & 548.1 \\
Global GNN-SHAP & 5 & 2 & 226+30 & 58 & 28 & 929,744.9 & 428.1 & 17,938 & 695.5 \\
\midrule
All controls & 1 & Full & 226+68 & 43 & 18 & 929,450.6 & 842.1 & 24,555 & 828.1 \\
\bottomrule
\end{tabular}}
\end{table}
\FloatBarrier

\subsection{Methodological Limitations}
The results should be read with the following caveats: (i) 50 of 52 adaptive rounds ended at the SLSQP iteration limit, so differences between methods may partly reflect solver truncation; (ii) no reference interior-point OPF solution is available for 1.0$\times$, 1.1$\times$, and 1.2$\times$, so remaining violations cannot be attributed to infeasibility of the case; (iii) thermal ratings are constructed rather than measured; (iv) each case is a single run, and the tested load levels are those used to train the surrogate; (v) transformer taps are treated as continuous; and (vi) reported times exclude surrogate training and the one-off global SHAP computation, while local GNN-SHAP times include attribution in rounds where every remaining candidate is selected.


\section{Conclusion}
\label{sec:conclusion}
This study presented a two-stage, market-merit-preserving control-selection framework for the IEEE 300-bus system, comparing AC Sensitivity, GNN-Grad, GNN-SHAP, and Global GNN-SHAP under three load levels. At nominal load, voltage and reactive controls alone removed all violations for every method, with no $P_g$ redispatch and final generation costs within 0.01\% of each other, whereas full-space optimization saved 0.5\% in cost but shifted 1,602~MW and left one violation. At 1.1$\times$, limited redispatch was needed, and Global GNN-SHAP achieved the lowest cost (821,044.4~\$/h) with a 943~MW shift, against 1,542~MW for full space. At 1.2$\times$, no selective method reached feasibility; Global GNN-SHAP left the fewest violations (58), and full-space optimization left 43 with roughly twice the redispatch.

Three takeaways follow. First, the practical benefit of selection is smaller redispatch rather than less computation, since run times were comparable to full-space optimization. Second, Global GNN-SHAP was weakest at small control budgets but strongest once generator controls were unlocked, so its ranking is better judged by final results than by early rounds. Third, the gap to full-space optimization at higher loads shows that restricting controls has a cost. These findings should be read with the stated limitations: single runs, an iteration-capped solver, no reference OPF solution, and test loads that match the training loads. Future work should raise the iteration limit, add reference solutions, and test unseen loads, outages, and repeated seeds before any method is claimed to be generally superior.

\section*{Data and Source Codes Availability}
The model code and benchmark results are available at \url{https://github.com/MohamedAbuella/opf-gnn-shap-market-merit-adaptive-control-300bus}.

\bibliographystyle{elsarticle-num}
\bibliography{OPF_SHAP}

\end{document}